\documentclass{optica-article}

\journal{opticajournal} 

\articletype{Research Article}

\usepackage{makecell}
\usepackage{booktabs,tabularx}
\usepackage{minted}
\usepackage{xcolor}
\usepackage{xparse}

\usepackage{siunitx}

\usepackage{arydshln} 
\usepackage{algorithm}
\usepackage{algpseudocode}

\definecolor{bg}{rgb}{0.95,0.95,0.95}

\usepackage{lineno}

\newcommand{\avg}[1]{\langle #1 \rangle}

\begin{document}

\title{Optimization of error diffusion for digital micromirror devices}

\author{E.~Gvozdiovas,\authormark{1,2,3} I.~B.~Spielman,\authormark{2,3,*}}

\address{\authormark{1}Institute of Theoretical Physics and Astronomy, Vilnius University, Saulėtekio 3, LT-10257 Vilnius, Lithuania\\
\authormark{2}Joint Quantum Institute, University of Maryland, College Park, Maryland 20742, USA\\
\authormark{3}National Institute of Standards and Technology, Gaithersburg, Maryland 20899, USA}

\email{\authormark{*}ian.spielman@nist.gov}

\begin{abstract*} 
Digital micromirror devices imprint arbitrary binary spatial structure onto optical fields.
When combined with spatial halftoning (i.e., dithering), these binary patterns can approximate continuous-tone (grayscale) images.
However, halftoning artifacts as well as aberrations in the imaging system cause the output to deviate from the target.
We demonstrate a numerical procedure that minimizes this deviation by optimizing the halftoning process's error-diffusion kernel based on specific properties of the underlying optical system.
We find that target-specific optimization reduces the root mean square residual relative to standard Floyd--Steinberg halftoning by approximately $50\ \%$ in a typical case, with reductions ranging from $9\ \%$ to $86\ \%$.
Going beyond this, we optimize a general-use kernel that performs well across several image families, yielding an average $31\ \%$ improvement.
\end{abstract*}

\section{Introduction}\label{Sec_Introduction}

Digital micromirror devices (DMDs) are rapidly reprogrammable, two-dimensional (2D) arrays of micromirrors that toggle between two distinct angles~\cite{Sampsell1994}.
Due to their ability to apply arbitrary binary patterns on incident optical fields, DMDs are widely used in both laboratory and industrial settings~\cite{Dudley2003}, and serve as high-speed alternatives to liquid-crystal spatial light modulators~\cite{Ren2015, Stilgoe2016}.
In atomic, molecular, and optical (AMO) laboratories, they are particularly valuable for quantum simulation and control~\cite{Fukuhara2013,Preiss2015,Ha2015}, for example by engineering tunable potentials for optical trapping~\cite{Gauthier2016}.

In optical beam shaping applications such as these, generating smooth intensity profiles is essential (for example, harmonic trapping requires a smooth parabolic potential).
This requirement is in tension with the fact that DMDs cannot directly produce continuous-tone patterns due to their binary structure.
To overcome this, spatial halftoning~\cite{Knowlton1972,Ulichney1999} can emulate grayscale variation by manipulating the spatial distribution of pixels, employing techniques such as ordered dithering~\cite{Bayer1973} and error diffusion~\cite{FS1976}.
Naturally, halftoning techniques are imperfect, leaving artifacts in the final image such as banding and checkerboarding (spatial analogs to color quantization in digital image processing).

A crucial property of an imaging system is its numerical aperture (NA).
Although it might seem that a larger NA -- and therefore improved resolution -- would be universally preferred, reality is more nuanced: in our case, for halftoning to work in the first place, NA-limited resolution is required to ``blur'' out high spatial frequency structure created by DMD quantization.
Additional imaging system limitations such as optical aberrations can further alter the final image.

\begin{figure}[tbp]
\centering\includegraphics{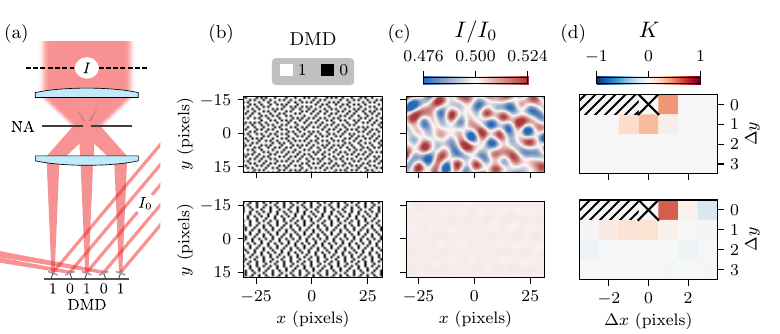}
\caption{
DMD halftoning and optimization.
(a) Representative finite-NA imaging system.
(b) Binary patterns displayed on the DMD and (c) resulting optical intensity for a target fractional intensity $f = 0.5$ (the ``half'' family from Table~\ref{table_families}).
(d) Corresponding error-diffusion kernels (top: Floyd--Steinberg; bottom: optimized).
\label{Fig_1}}
\end{figure}

In this work, we describe a protocol for designing bespoke error-diffusion kernels for realistic optical systems and sets of target patterns.
Our method is illustrated in Fig.~\ref{Fig_1}, and (a) depicts a representative finite-NA system that images the DMD onto an image plane (dashed line), an atomic ensemble in our application.
In this schematic, the light rays illustrate the imaging geometry.
Panel (b) shows binary patterns displayed on the DMD; panel (c) plots the resulting optical intensity.
The two patterns were generated using the error-diffusion kernels shown in panel (d). Each pattern was generated for a uniform target intensity half that of the initial illuminating beam.
While both output patterns in panel (c) fluctuate around the target value, the optimized kernel (bottom row) produces visibly smaller fluctuations than conventional Floyd--Steinberg halftoning (top row).
More generally, this procedure generates a binary pattern with a trial kernel, propagates the resulting field through the modeled optical system, and adjusts the kernel coefficients to reduce the residual over a chosen set of target patterns. The optimization therefore produces a reusable kernel rather than optimizing each binary DMD pattern independently.

The remainder of the manuscript is structured as follows.
Section~\ref{Sec_Simulation} introduces the optical model, explains how error diffusion generates a binary DMD pattern for a desired output intensity, and presents the protocol for optimizing the kernel to bring the resulting image closer to the target.
Section~\ref{Sec_Results} details our findings for kernels optimized for a range of AMO-relevant families of patterns, including a general-use kernel, and discusses the implications.
Section~\ref{Sec_Conclusion} concludes. 

\section{Optical model and error-diffusion optimization}
\label{Sec_Simulation}

As illustrated in Fig.~\ref{Fig_1}(a), we consider a monochromatic optical field of wavelength $\lambda$ impinging upon an array of equally spaced square micromirrors with pitch $\Delta$. We denote the binary orientation state of each pixel $(i,j)$ by $D_{i,j}\in\{0,1\}$.
Reflection from this periodic array is distributed among diffraction orders whose directions need not coincide with the ray-optics reflection angle of an individual micromirror.
We choose the input angle such that the primary diffraction order leaves the DMD normal to its surface and propagates along the optical axis of the imaging system. The imaging system comprises two lenses and an aperture in their Fourier plane that defines the object-space NA.
Light in the other diffraction orders is excluded from the modeled imaging path.

We model the DMD as a binary amplitude mask $D(x,y)$ set by the DMD's state $D_{i,j}$ for pixel-centers $(x_i,y_j)=\Delta\times(i+1/2,j+1/2)$. 
At the DMD plane (object plane), this maps the input optical field $E_0$ to $E_0 D(x,y)$; the resulting output field at the atomic ensemble (image plane) $E(x,y)$ therefore includes the joint impact of the imaging system's NA and imperfections, as well as the DMD.
We correspondingly define the object-plane and image-plane optical intensities as $I_0(x,y)$ and $I(x,y)$.
For the complex field amplitudes used here, the time-averaged intensity is given by $I=c\varepsilon_0|E|^2/2$, where $c$ is the speed of light and $\varepsilon_0$ is the electric constant.

We describe the imaging system as an ideal in-focus coherent relay~\cite{Putra2014} in which the lenses in Fig.~\ref{Fig_1}(a) perform an optical Fourier transform going from the object plane to the Fourier plane, and an inverse Fourier transform going to the image plane.
This is numerically implemented via $E=\mathcal F^{-1}[P_{\mathrm{NA}}\,\mathcal F(E_0 D)]$: first applying the DMD mask to an initially uniform field $E_0$, then Fourier transforming the resulting field with $\mathcal F$, setting all components with $|\mathbf{k}|>k_{\mathrm{NA}}=\mathrm{NA}\times 2\pi/\lambda$ to zero with a Fourier mask $P_{\mathrm{NA}}$, and inverse Fourier transforming the result with $\mathcal F^{-1}$ to obtain $E(x,y)$.
Although we choose not to model optical aberrations and loss, they can be introduced at the Fourier plane by applying an additional complex mask~\cite{Altuntas2021}.
Thus, the simulations reported here assume otherwise ideal NA-limited imaging.

\subsection{Target preparation and error diffusion}
\label{Sec_Generating_Images}

We now turn to our procedure for obtaining DMD masks $D(x,y)$ that yield image-plane intensities $I(x,y)$ closely approximating a target $I_t(x,y)=f(x,y) I_{\rm on}$ with a desired intensity fraction $f(x,y)$ relative to the all-on reference intensity $I_{\rm on}$.
For simplicity, we focus on uniform illumination, with $I_{\rm on}=I_0$.
In the following, we first outline our procedure for preprocessing a target intensity, then review the numerical implementation of error diffusion, and conclude by describing our process for obtaining optimized error-diffusion kernels $K$.

Because the DMD physically modulates the optical electric field, not the intensity, we focus our halftoning task on reducing the field amplitude to a fraction $g(x,y) = \sqrt{f(x,y)}$.
When the coherent imaging system suppresses micromirror-scale structure, the local on-mirror fraction approximates the transmitted field-amplitude fraction.
For example, to reduce the intensity by half (i.e., $f=0.5$) one leaves approximately a fraction $\sqrt{0.5} \approx 0.707$ of the micromirrors in the $D=1$ ``on'' state, as shown in Fig.~\ref{Fig_1}(b)--(c).

We obtain the halftoned binary counterpart $D(x,y)$ of $g(x,y)$ using standard error diffusion~\cite{FS1976,Knox1999}, which determines the state of individual pixels by scanning successive rows of the image starting from the top-left corner.
After assigning the state of a specific pixel, this process distributes the quantization error to neighboring, not-yet-visited pixels according to the weights of an error-diffusion kernel $K(\Delta x,\Delta y)$,  where $\Delta x$ and $\Delta y$ denote integer horizontal and vertical offsets from the pixel being quantized.
Algorithm~\ref{alg:error_diffusion} describes our numerical implementation of error diffusion.
Two example kernels are shown in Fig.~\ref{Fig_1}(d) with the pixel being quantized marked by a cross and the already processed pixels hatched.

In practice, these kernels have compact support, and the kernel size $S_K$ is the largest absolute horizontal or vertical pixel offset with a nonzero coefficient: for example, for $S_K=3$, there are 24 kernel coefficients. 
Conventionally, kernel coefficients sum to $1$ to redistribute the full quantization error; however, because we optimize the intensity rather than the field amplitude, we allow coefficient sums below one.
Furthermore, to keep the quantization error from growing as the scan proceeds, we require the error-diffusion recursion to be linearly stable (Appendix~\ref{App_Stability}).

\begin{algorithm}[tb]
\caption{Raster error diffusion}
\label{alg:error_diffusion}
\begin{algorithmic}[1]
\Require $N_x\times N_y$ target amplitude array $g(x,y)$ and kernel $K$
\State $\epsilon(x,y) =  g(x,y)$ for all pixels \Comment{initialize diffused error state}
\For{each row $y$} \Comment{top to bottom}
    \For{each column $x$} \Comment{left to right}
        \State $D(x,y) =  \operatorname*{arg\,min}_{d\in\{0,1\}}|\epsilon(x,y)-d|$ \Comment{round to nearest binary}
        \State $q = \epsilon(x,y)-D(x,y)$ \Comment{quantization error}
        \ForAll{offsets $(\Delta x,\Delta y)$} \Comment{error-diffusion loop}
            \State $(x',y') = (x+\Delta x,y+\Delta y)$
            \State $\epsilon(x',y') = \epsilon(x',y')+qK(\Delta x,\Delta y)$
        \EndFor
    \EndFor
\EndFor
\State \Return $D$
\end{algorithmic}
\end{algorithm}

In the following section, we describe our process for selecting optimized error-diffusion kernels by minimizing the image-plane residual between the generated intensity and the target, and any given kernel is optimized over a specific family of target intensity patterns.

\subsection{Kernel optimization}
\label{Sec_Optimization}

We minimize the mean squared error (MSE)
\begin{align}
R &= \frac{1}{N_t}\sum_j\avg{(f^{(j)}_{\rm sim}-f^{(j)})^2}_{\rm pix}\label{eq:error}
\end{align}
between simulated fractional intensities $f^{(j)}_{\rm sim}$ and the corresponding target fractions $f^{(j)}$ by varying the coefficients of the error-diffusion kernel $K$.
Here, $\avg{\cdot}_{\rm pix}$ denotes the spatial average over pixels and $j$ indexes a collection of $N_t$ targets. 
Each simulated fractional intensity $f^{(j)}_{\rm sim}=I^{(j)}_{\rm sim}/I_{\rm on}$ is expressed in terms of $I^{(j)}_{\rm sim}$, the image-plane intensity computed from the optical model discussed in Sec.~\ref{Sec_Simulation}.

For a fixed target and kernel, error diffusion generates a deterministic output; however, translating an otherwise unchanged target pattern by a single pixel can drastically change this result.
We generated an ensemble of statistically equivalent masks by randomizing the field target $g$ in a ten-pixel-wide strip along the edges of the array.
For fixed $K$, each repetition of this ``edge scrambling'' technique yields a different halftoned array $D$ and output $I_{\rm sim}$ for the same target within the evaluated region.
This is slightly analogous to data augmentation in machine learning and allows us to (1) quantify the uncertainty in $R$, and (2) optimize $K$ for ensemble-averaged performance rather than overfitting to very specific halftoning patterns.
To avoid edge effects, we set the amplitude mask $D$ within the randomized strip to zero after halftoning, and evaluate the spatial average $\avg{\cdot}_{\rm pix}$ only within the central 65\ \% of each linear dimension of the array.

\subsection{Implementation details}
\label{Sec_Targets}

Our simulated DMD consists of an array of $N_x \times N_y = 1920 \times 1080$ square micromirrors with side length $d = \SI{10.8}{\micro\meter}$.
This array is projected to the image plane by a demagnifying imaging system (magnification $M=0.065$) with object-space numerical aperture $\text{NA} = 0.01$.
For an optical wavelength of $\lambda = \SI{790}{\nano\meter}$, the object-plane diffraction-limited resolution scale is $0.61\lambda/\mathrm{NA} \approx \SI{50}{\micro\meter}$, considerably larger than the micromirror side length $d$, thereby providing the blurring required for effective halftoning.

We generate optimized kernels $K$ for a range of target patterns grouped into 
``families'' (see Fig.~\ref{Fig_3} for some examples).
Each image family consists of several targets generated by varying the parameters used to define that family (see Table~\ref{table_families}).
These families range in complexity from the simplest case of a uniform intensity (``flat'', including the special case $f=0.5$ everywhere, ``half''), through a range of sinusoidally modulated, linear-gradient and box-shaped patterns (``sin\_1D'', ``sin\_2D'', ``linear'', ``box'') to a more complex cylindrically symmetric family (``mix'', see Appendix~\ref{App_Mix}).
We also include a ``global'' collection that combines all of the individual families: in this case, we minimize the residual $R$ averaged across the constituent families, thereby weighting families equally regardless of the number of targets they contain.

\begin{table}[tb]
\centering
\begingroup
\fontsize{9.5}{11.5}\selectfont
\setlength{\tabcolsep}{5pt}
\renewcommand{\arraystretch}{1.35}
\newcommand{\TargetDefinitionWidth}{2.2in}
\begin{tabularx}{\textwidth}{@{}l
  >{\raggedright\arraybackslash}p{\TargetDefinitionWidth}
  >{\raggedright\arraybackslash}X r@{}}
\toprule
\textbf{Family} & \textbf{Target definition} & \textbf{Variations} & \textbf{Targets}\\
\midrule
half & $f=0.5$ & --- & 1\\
flat & $f=c$ & $c\in[0.1,0.9]$ & 7\\
\addlinespace[3pt]
sin\_1D & $f=m[1+A\sin(2\pi x\nu+\phi)]$ & $m=0.5$;\newline $A\in[0.5,1]$;\newline $\nu\in[3\times10^{-3},0.1]$;\newline rotation $0^\circ$--$135^\circ$ & 24\\
sin\_2D & $f=m[1+A\sin(2\pi x\nu)\cos(2\pi y\nu)]$ & $m=0.5$;\newline $A\in[0.25,0.75]$;\newline $\nu\in[1.4\times10^{-3},0.05]$;\newline rotation $0^\circ$--$45^\circ$ & 12\\
linear & $f=c+sx$, clipped to $[0,1]$ & $c=0.5$;\newline $s\in[1.4\times10^{-3},1.4\times10^{-2}]$;\newline rotation $0^\circ$--$315^\circ$ & 24\\
box & sin\_1D inside a rectangle; \newline $f=1$ outside & $m=0.125$, $A=1$;\newline $\nu=11\times10^{-3}$;\newline$\phi\in[0^\circ,324^\circ]$ & 10\\
mix & Radial profile $f = F(r)$ \newline defined in Appendix~\ref{App_Mix} & $r_{\rm max} \in[175, 350]$;\newline inversion $f\mapsto 1-f$ & 6\\
\midrule
global & Combination of the families above & --- & 84\\
\bottomrule
\end{tabularx}
\endgroup
\caption{
Target definitions, varied quantities, and number of targets in each pattern family.
}
\label{table_families}
\end{table}

To suppress wraparound artifacts in the FFT modeling described in Sec.~\ref{Sec_Simulation}, every target intensity is multiplied by a two-dimensional window $W(x,y,\alpha) = w(x,\alpha) w(y,\alpha)$.
Here, $w$ is a standard 1D Tukey window with taper parameter $\alpha=0.15$; this leaves the central 85\ \% of both linear dimensions unchanged, and smoothly tapers to zero at the edges.

Unless otherwise stated, we augment each target image with 10 edge-scrambled realizations during optimization, and redraw them at each optimizer generation.
We denote the residual averaged over these realizations as well as the target images in that family as $\avg{R}$.
We initialize independent searches from each of the standard error-diffusion kernels~\cite{FS1976,jajuni1976,stucki1981,Shiau1993,ShiauFan1996} listed in Supplement 1 and one signed random kernel.
We minimize $\avg{R}$ using the covariance matrix adaptation evolution strategy (CMA-ES)~\cite{Hansen2001}, using the stopping condition documented in Supplement 1, and each search is capped at 2000 generations and can also stop on CMA-ES termination criteria.
In addition, we report the standard error of the root mean square (RMS) residual $\sqrt{\avg{R}}$ for each family, quantifying the observed statistical uncertainties across the set of images and edge scrambles.
The selected kernel is evaluated on 100 independent test scrambles per target, which do not enter optimization or selection.

\section{Results}
\label{Sec_Results}

We now describe the results of the two-stage process used to optimize kernels for each of the image families introduced above and shown in Table~\ref{table_families}.
The first stage (Sec.~\ref{Sec_Size}) compares kernels of different sizes, using only the ``flat'' family.
Informed by these results, the second stage fixes the kernel size at $S_K=3$ and then applies the optimization procedure of Secs.~\ref{Sec_Optimization} and \ref{Sec_Targets} to the complete set of image families.

\subsection{Kernel size}
\label{Sec_Size}

\begin{figure}[bt!]
\centering\includegraphics[scale=1.0]{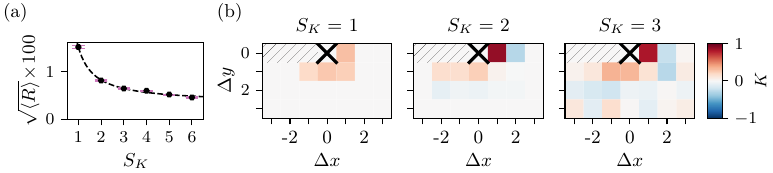}
\caption{
\label{Fig_2}
Kernel optimization.
(a) Root mean square residual $\sqrt{\avg{R}} \times 100$ as a function of kernel size $S_K$ for the ``flat'' family, with 100 edge scrambles per target.
Error bars show pooled standard errors.
The dashed line is a shifted power-law with exponent $-1$, serving as a guide to the eye.
All kernels passed the sampled linear-stability test described in Appendix~\ref{App_Stability}.
(b) Optimized kernels with $S_K=1,2,3$ from (a).}
\end{figure}

We select the kernel's support by comparing the residuals as a function of $S_K$ using kernels optimized for the seven-image ``flat'' family.
This process began with $S_K=1$, seeded with all suitable standard kernels and one signed random kernel.
We then optimized progressively larger kernels, incorporating into the pool of initial-guess candidates the preceding size's optimized kernel as well as suitable standard kernels and a signed random kernel.
Figure~\ref{Fig_2}(a) plots the RMS residual $\sqrt{\avg{R}}$ against $S_K$ and shows that the largest gain comes from increasing the kernel size from $S_K=1$ to $S_K=2$; $S_K = 3$ offers a further gain, with diminishing returns beyond that point.
We therefore use $S_K = 3$ for the comparisons below.

In our demagnifying imaging system (with magnification $M=0.065$), the micromirror pitch at the image plane is $M d \approx \SI{0.7}{\micro\meter}$, small compared to the image-space Airy-disk radius $r \approx 0.61\ M\lambda/\mathrm{NA} \approx \SI{3.1}{\micro\meter}$.
Local averaging across the $\approx60$ micromirrors within a diffraction-limited spot converts the binary field pattern into a grayscale amplitude.
This averaging may help explain why the gains diminish as the kernel support approaches the optical smoothing scale.
Indeed, the seven-pixel horizontal support of the $S_K=3$ kernel nearly spans the spot's full diameter of $\approx9$ projected pixels, potentially balancing a reduction in resolution associated with larger $S_K$ with the many gray levels needed to fully recover the continuous grayscale target.
We expect larger kernels ($S_K>3$) may perform better in systems with more pixels per diffraction-limited spot.
Figure~\ref{Fig_2}(b) shows optimized kernels for $S_K=1,2,3$; their structure is similar to that of standard error-diffusion kernels with predominantly positive coefficients that generally decrease in magnitude with distance from the origin.

\subsection{Performance across target families}
\label{Sec_Results_Families}

\begin{figure}[tb]
\centering\includegraphics[scale=1.0]{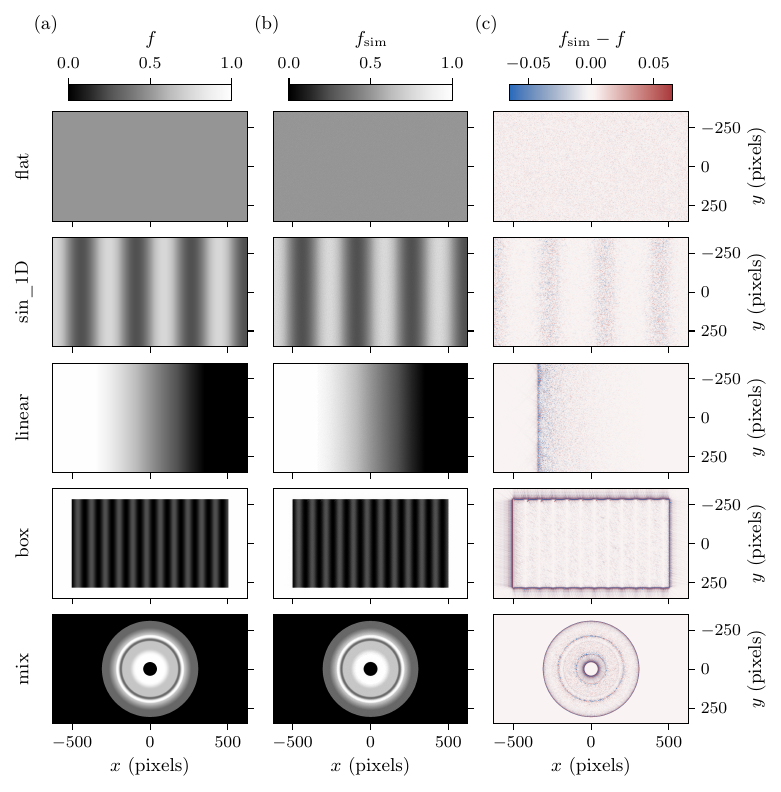}
\caption{
Halftoning of different pattern families with their family-specific optimized kernels. 
Each row shows one image from its family plotted over the region where $R$ is calculated.
(a) Target fractional intensity $f$.
(b) Simulated fractional intensity $f_{\rm sim}$.
(c) Fractional intensity residual $f_{\rm sim} - f$.
}
\label{Fig_3}
\end{figure}

\renewcommand{\arraystretch}{1.33}
\begin{table}[tb!]
\resizebox{\textwidth}{!}{
\begin{tabular}{lllllllll}
\hline
                  & half                & flat             & sin\_1D          & sin\_2D          & linear            & box               & mix              & global           \\
\hline
 half\_3          & \textbf{0.17560(3)} & 5.8(2)           & 6.92(5)          & 5.22(5)          & 4.37(5)           & 3.581(3)          & 2.79(3)          & 4.61(3)          \\
 flat\_3          & 0.6047(3)           & \textbf{0.64(1)} & 3.37(6)          & 0.791(8)         & 0.627(6)          & 3.429(3)          & \textbf{1.53(1)} & 1.97(2)          \\
 sin\_1D\_3       & 0.4853(2)           & 0.99(3)          & \textbf{3.18(5)} & 0.83(1)          & 0.647(6)          & 3.458(3)          & 1.55(1)          & 1.96(2)          \\
 sin\_2D\_3       & 0.2957(2)           & 1.36(6)          & 3.39(6)          & \textbf{0.58(2)} & 1.65(5)           & 3.503(3)          & 1.57(1)          & 2.11(2)          \\
 linear\_3        & 0.5055(3)           & 0.77(2)          & 3.31(6)          & 0.708(9)         & \textbf{0.515(5)} & 3.442(3)          & \textbf{1.52(1)} & \textbf{1.95(2)} \\
 box\_3           & 0.9452(5)           & 1.74(5)          & 3.69(6)          & 1.251(7)         & 1.21(2)           & \textbf{3.332(3)} & 3.62(4)          & 2.53(2)          \\
 mix\_3           & 0.5606(3)           & 0.79(2)          & 3.35(6)          & 0.740(9)         & 0.551(5)          & 3.427(3)          & \textbf{1.52(1)} & 1.97(2)          \\
 global\_3        & 0.3800(2)           & 0.78(3)          & \textbf{3.23(6)} & 0.67(1)          & 0.566(6)          & 3.434(3)          & \textbf{1.53(1)} & \textbf{1.93(2)} \\
 \hdashline
 FS\_1            & 1.2750(5)           & 1.87(5)          & 5.29(8)          & 1.83(2)          & 1.21(2)           & 3.644(3)          & 1.67(2)          & 2.78(3)          \\
\hline
\end{tabular}
}
    \caption{
    Root mean square residual $\sqrt{\avg{R}} \times 100$ for various pattern families (columns) halftoned with different error-diffusion kernels (rows).
Parentheses give standard errors in the last quoted digits, with 100 edge-scrambled realizations per target.
Bold entries differ from the lowest residual among the tested kernels in each column by no more than the sum of the two standard errors.
Kernels are labeled by their optimization target followed by the kernel size $S_K$.
``FS\_1''\ (below the dashed line) denotes Floyd--Steinberg halftoning.
See Supplement 1 for a full listing of the kernels obtained.
}
\label{table}   
\end{table}

As summarized in Table~\ref{table}, we independently optimized kernels for each family using $S_K=3$.
Figure~\ref{Fig_3} compares representative target images (a), simulated output intensities (b), and their residuals (c).
These reveal several trends:
1) Constant regions exhibit spatial noise;
2) This noise level is larger in regions of higher intensity; and
3) Sharp jumps are poorly reproduced.

Each of these observations can be understood from the properties of the DMD projection process.
First, ``noise'' arises from the quasi-random pixel arrangements produced by halftoning.
Second, because DMDs modulate the field amplitude, amplitude-independent ``errors'' give intensity fluctuations that grow as $\sqrt{I}$ to first order.
Third, the loss of sharp features is unavoidable because the spatial filtering needed for halftoning also removes the high spatial frequencies needed to maintain sharp features.

Table~\ref{table} compares RMS residuals of optimized kernels to those of Floyd--Steinberg (bottom row) with uncertainties given by the standard error over the ensembles specified in the caption.
Bold entries mark kernels performing within the quoted uncertainties of the best-performing kernel in each column, all of which outperform Floyd--Steinberg.
For comparisons with each kernel's optimization targets, the ``half'' target has the largest reduction relative to Floyd--Steinberg of 86\ \%, while the smallest reduction of just 9\ \% occurs for the ``box'' family.
Gains are particularly small for images with sharp edges (``box'' and ``mix''), where the finite imaging resolution limits edge fidelity, leaving less room for improvement.

These gains within specific families can come at the expense of performance on other families; for example, the ``half\_3'' kernel gives larger residuals than Floyd--Steinberg on the ``sin\_1D'', ``sin\_2D'', and ``flat'' families.
The globally optimized ``global\_3'' kernel outperforms Floyd--Steinberg on all seven families, with residuals within the quoted uncertainties of the best tested kernel for ``sin\_1D'', ``mix'', and the ``global'' collection.

\section{Conclusion and outlook}
\label{Sec_Conclusion}

We demonstrated a numerical procedure for optimizing error-diffusion kernels for a specified optical system by adjusting the kernel coefficients across collections of related continuous-tone patterns.
The resulting family-specific kernels outperformed standard Floyd--Steinberg on their respective optimization targets.
Further iterations of the optimization procedure using different initial seeds could yield further improvements.

This initial study focused on uniform input beams; however, this can easily be extended to account for the inhomogeneous profile of realistic inputs such as standard Gaussian beams.
Moreover, the coefficients of the kernel can even depend on local intensity~\cite{Ostromoukhov2001} to seek further improvements.
Important next steps would be in situ or even real-time feedback optimization of the kernel coefficients in experimental setups~\cite{Tajik2019,Zhao2026}.

The binary mask generated by error diffusion is by no means unique. 
There may exist many other arrangements of $D(x,y)$ that reproduce the target image with comparable or lower residuals.
Although exhaustive search over the full binary configuration space of $D(x,y)$ is operationally intractable, iterative direct binary searches can perform well~\cite{Dorrer2018}.
Standard error diffusion is a single-pass line-scan approach that introduces an artificial directionality. 
Our approach could be extended to different scan patterns such as serpentine or spiral scans, or even wavefront traversal~\cite{Naiman1996}.
Further iterative extensions to error diffusion with nearly radially symmetric kernels (i.e., including negative $\Delta y$) could reduce the scan bias~\cite{Fung2013}.
Alternatively, machine-learning methods using architectures such as U-Net~\cite{Ronneberger2015} may also provide a practical route to single-shot direct binary-mask generation, building on existing work using neural networks and error-diffusion quantization~\cite{Xie2024}.

\appendix

\section{Radial target profile}
\label{App_Mix}

The ``mix'' family is motivated by the diverse range of ring-shaped optical traps used in cold-atom experiments~\cite{Gauthier2016,Eckel2018}.
It combines constant regions, ramps, oscillations, and sharp edges to optimize halftoning kernels over representative features.
The particular combination used here is a numerical benchmark and is unlikely to be a useful trapping potential.

The patterns of the ``mix'' family are expressed in terms of the radial coordinate $r=\sqrt{x^2+y^2}$, and the pattern's radial interval $0\leq r\leq r_{\rm max}$ is divided into eight equal-width regions.
Writing $u=8r/r_{\rm max}$, the target fraction is $f(x,y)=F(r)$, with
\begingroup
\renewcommand{\arraystretch}{1.08}
\begin{equation}
F(r)=\begin{cases}
0, & 0\leq u<1,\\
1, & 1\leq u<2,\\
1-\dfrac{1}{3} \Big[ 3(u-2)^2 - 2(u-2)^3 \Big], & 2\leq u<3,\\
\dfrac{2}{3}, & 3\leq u<4,\\[7pt]
\dfrac{2}{3}-\dfrac{1}{3}\sin\!\Big[2\pi(u-4)\Big], & 4\leq u<5,\\[7pt]
\dfrac{2}{3}-\dfrac{u-5}{3}, & 5\leq u<6,\\[7pt]
\dfrac{1}{3}, & 6\leq u<7,\\
0, & 7\leq u.
\end{cases}
\label{eq:mix_profile}
\end{equation}
\endgroup
Here, the third region ($2 \le u \le 3$) uses a rescaled cubic smoothstep function, decreasing from $1$ to $2/3$.
Varying $r_{\rm max}$ changes the radial extent of the features, and inversion replaces $f$ by $1-f$.

\begin{figure}[tb]
\centering\includegraphics[]
{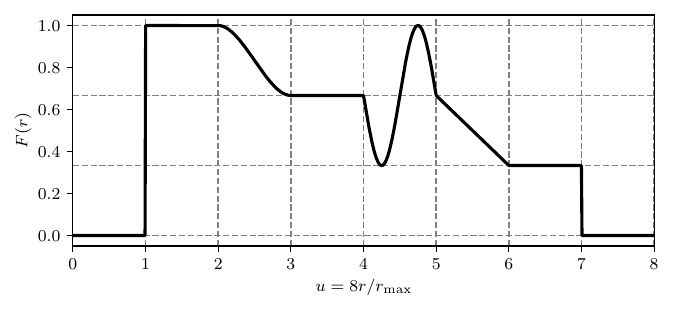}
\caption{Radial benchmark profile used in the ``mix'' family.
Vertical dashed lines mark the boundaries of the eight equal-width radial regions.
}
\label{Fig_Mix_Profile}
\end{figure}

\section{Error-diffusion stability analysis} \label{App_Stability}

Error diffusion is a feedback process where the quantization error $q$ at one pixel changes the running state $\epsilon$, and therefore the quantization error, at later pixels.
The quantization and update steps of Algorithm~\ref{alg:error_diffusion} combine to give
\begin{equation}
q(x,y) = \sum_{\Delta x,\Delta y} K(\Delta x,\Delta y)\, q(x-\Delta x,y-\Delta y) + g(x,y) - D(x,y),
\label{eq:error_recursion}
\end{equation}
a recursion with linear feedback for $q$ where the difference $g-D$ serves as a driving term.
We test for exponentially growing modes by considering undriven solutions $q\propto e^{ikx}\lambda^{y}$: a pattern with horizontal wavevector $k$ that is multiplied by $\lambda$ from each row to the next.
These obey
\begin{equation}
\sum_{\Delta x,\Delta y} K(\Delta x,\Delta y)\, e^{-ik\Delta x}\lambda^{-\Delta y} = 1,
\label{eq:row_modes}
\end{equation}
a polynomial equation with up to $S_K$ solutions $\lambda_j(k)$.
We call a kernel linearly stable when $|\lambda_j(k)|\leq 1$ for all $k$ and $j$, and when the analogous condition holds for the recursion along a single row, given by the $\Delta y=0$ terms of Eq.~(\ref{eq:error_recursion}).

A kernel that violates this condition supports a periodic error pattern that grows exponentially as the scan proceeds, potentially imprinting unwanted structure on $D$.
The uniform contribution at $k=0$ is the simplest case: when the coefficients sum to more than one, a uniform error grows from row to row, whereas a sum of exactly one gives $\lambda=1$, the marginal case of conventional kernels in which the mean error is conserved.
During optimization we evaluate $\lambda_j(k)$ on 1025 equally spaced wavevectors $0\leq k\leq\pi$; we shift candidate kernels whose coefficients sum to more than one uniformly to unit sum, and redraw from the CMA-ES distribution any candidate that remains unstable.

\begin{backmatter}
\bmsection{Funding}
This work was partially supported by the National Institute of Standards and Technology; the National Science Foundation through the Quantum Leap Challenge Institute for Robust Quantum Simulation (grant OMA-2120757); and the Air Force Office of Scientific Research Multidisciplinary University Research Initiative ``RAPSYDY in Q'' (No. FA9550-22-1-0339).

\bmsection{Acknowledgment}
We acknowledge Y.~Geng for helpful insights.

\bmsection{Disclosures}
The authors declare no conflicts of interest.

\bmsection{Data Availability}
Data underlying the results presented in this paper are available in Supplement 1.

\bmsection{Supplemental document}
See Supplement 1 for Python scripts containing the error-diffusion algorithm and our optimized kernels, as well as the data supporting our numerical results.

\end{backmatter}

\bibliography{main}

\end{document}